# Machine Learning for Particle-State Prediction and Uncertainty-Guided Experiment Selection in Suspension Plasma Spraying

Deepak Kumar Cheranjeev Rama[1], Vikram Hastak[1], Kah Leng[1], Geert De Maere[3], Grazziela P Figueredo[2], Nicholas Curry[4], Tanvir Hussain[1]*

[1] *Centre of Excellence in Coatings and Surface Engineering (CE-CSE), Faculty of Engineering, University of Nottingham, Nottingham, NG7 2RD*

[2] *Health Informatics, School of Medicine, University of Nottingham, Nottingham, NG7 2HA, United Kingdom*

[3] *School of Computer Science, University of Nottingham, University Park, Nottingham, NG7 2RD, UK*

[4] *Thermal Spray Innovations, Klagenfurt, 9020, Austria*

Tanvir.hussain@nottingham.ac.uk, + 44 115 951 3795

## Abstract

Suspension plasma spraying (SPS) produces coatings by injecting a liquid suspension of fine particles into a high-temperature plasma jet. Particle temperature and velocity influence coating formation but are difficult to predict because solvent evaporation, particle heating and acceleration are coupled. Selecting suitable spray conditions can require costly experiments, while point predictions do not convey the range of mean particle temperatures and velocities that may be observed under untested spray conditions.

This study evaluated an uncertainty aware machine learning framework using 74 water and ethanol based SPS experiments. Linear regression, random forest, extreme gradient boosting, a neural network and gaussian process models were compared using stratified five-fold cross validation. Models predicted mean in-flight particle temperature and velocity from gas flow rates, solvent boiling point and particle size. The Matérn kernel 2.5 gaussian process achieved cross-validated $R^2$ values of 91% for temperature and 94% for velocity and provided predictive intervals.

This study combines gaussian process prediction of particle temperature and velocity in water and ethanol based SPS with experimental assessment of predictive intervals on new, model selected spray conditions and model-based analysis of gas sensitivities. The eight model suggested spray conditions were then tested in new SPS experiments. The nominal 95% predictive intervals contained all eight velocity measurements and all four water-based temperature measurements, while two of four ethanol temperature measurements fell outside. For particle temperature, sensitivity analysis indicated solvent conditioned responses, with nitrogen showing the largest modelled sensitivity magnitude in ethanol and hydrogen in water. These findings show how probabilistic predictions, experimental assessment and model interpretation can support SPS condition selection while revealing limitations that require further investigation.

## 1. Introduction

Suspension plasma spraying (SPS) is a thermal spraying process used to create thermal barrier coatings (TBC) for engine components operating at extreme high temperatures. These engine components mainly in industrial gas turbines and aero engines reach temperatures up to 1700 °C which is well beyond the melting point of the underlying superalloys. TBCs are used as topcoat on these engine components to reduce the heat transfer, which is a steep drop in temperature from the hot section to the superalloys. This combination of super alloys and TBCs allows the aero engines to function at extreme high temperatures increasing their fuel efficiency and thrust (Padture et al., 2002) ; (Clarke & Levi, 2003) ; (Tejero-Martin et al., 2019) .

SPS is one of the processes to create such TBCs, in this process sub-micron ceramic particles are injected into the high temperature plasma stream through a liquid solvent which could be either water or ethanol. The ceramic particles travelling through the plasma stream towards a substrate to form a coating undergo a thermo-fluidic phenomenon which consists of solvent evaporation, particle heating, melting, and acceleration (Fan & Bai, 2016) ; (Fauchais & Montavon, 2010) ; (Joulia et al., 2014) ; (Rampon et al., 2008) .This phenomenon determines the architecture of TBCs which ranges from dense lamellar layers to columnar and highly porous microstructures, each offering distinct combinations of thermal insulation, strain tolerance, and durability (Fan & Bai, 2016) ; (Rampon et al., 2008) .

In-flight particle temperature and velocity are two of the primary drivers for coating formation in the SPS process (Fauchais & Vardelle, 2010); (Mauer et al., 2010). These in-flight particle characteristics are determined by a range of plasma-generating conditions and other process variables, such as feed rate, stand-off distance, and scanning speed. The gas composition and flow rates used to generate the plasma, which are Argon (Ar), Nitrogen ($N_2$), and Hydrogen ($H_2$), in an axial injection plasma torch play a pivotal role. Small changes in gas flow rates can cause significant changes in plasma enthalpy, jet momentum, and evaporation dynamics. This makes predicting the SPS process volatile, as these coupled effects are highly sophisticated, thus making the selection of SPS process parameters largely trial and error and making experimental runs expensive (Mauer et al., 2010); (Mauer & Moreau, 2022).

Machine-learning (ML) methods have previously been applied to thermal spraying to capture nonlinear relationships between processing parameters, in-flight particle states and coating outcomes. Artificial neural networks (ANN) and fuzzy-logic models have been used to predict and control plasma-spray behaviour, while neural-network-based surrogate models have predicted particle temperature and velocity from process parameters or simulation-derived datasets (Bobzin et al., 2021); (Choudhury et al., 2013); (Kanta et al., 2008). These studies demonstrate that data-driven models can represent complex plasma-spray relationships, but they have predominantly focused on deterministic point-prediction performance rather than experimentally validated predictive uncertainty (Bobzin et al., 2021). (Memon et al., 2024) subsequently used gaussian process regression and active learning to predict in-flight particle characteristics and guide further experiments in atmospheric plasma spraying of silicon. This demonstrated how uncertainty aware modelling can support thermal spray experimentation. In SPS the additional interactions between the plasma jet and the liquid suspension introduce further challenges associated with solvent evaporation, particle heating and acceleration. Assessing predictive uncertainty under new SPS conditions can therefore help determine how useful such models are for experimental decision making.

Due to the SPS process’ expensive experimental runs, an ML model is needed which can give more than just a point prediction to assist material scientists with their design of experiments. Probabilistic models treat an output like a distribution rather than just a single number. This introduces uncertainty as part of the prediction process: the model provides an expected response based on the patterns learned from the data, while also estimating the possible upper and lower limits within which the true response is likely to fall (Rasmussen & Williams, 2005). Probabilistic models such as Gaussian Process (GP) are well suited for SPS processes because they can deal with sparse data, noisy measurements and continuous physical trends. GPs also have the concept of kernels; this allows the user to create a model based on the kind of physical relationship the scientific process involves (Abdar et al., 2021). This study has used the Matérn kernel as SPS process behaviour is expected to be continuous but not perfectly smooth, due to turbulent plasma-particle interactions. GPs provide the core probabilistic engine for an intelligent framework that supports predicted values, uncertainty estimation, and experiment selection.

This study investigates whether non-linear regression models can accurately predict mean in-flight particle temperature and velocity from gas flow and suspension descriptors. Linear, ensemble, neural-network, and gaussian-process models were trained to evaluate their relative predictive performance. We further explored whether the probabilistic uncertainty provided natively by a Matérn gaussian process model could offer useful information beyond point prediction alone, including identification of less reliable operating regions and interpretation of solvent dependent response behaviour. The study evaluates predictive interval reliability using real world SPS experiments and uses model-based sensitivity analysis to explore the process insights provided by the uncertainty aware GP framework. To the authors' knowledge, this is the first study to prospectively validate machine-learning predictive intervals for in-flight particle states in SPS against new, model-selected experiments, and to show where those intervals succeed (velocity, water-based temperature) and where they fail (ethanol-based temperature). Unlike previous GP studies in atmospheric plasma spraying (Memon et al., 2024), the inputs here include suspension descriptors, so the resulting models describe how gas–particle sensitivities depend on the solvent.

## 2. Methodology

This study develops an uncertainty-aware gaussian-process framework for predicting and interpreting in-flight particle temperature and velocity in SPS. The workflow comprises experimental data generation, stratified cross-validation, probabilistic surrogate modelling, uncertainty-guided experimental selection, validation using new SPS spray runs, and derivative-based interpretation of the learned process relationships.

### 2.1 Materials

A commercially available 8 wt.% yttria-stabilized zirconia (YSZ) suspension in ethanol, with a solid loading of 25 wt.%, was employed in this study. The ethanol suspension was supplied by Treibacher Industrie AG (Althofen, Austria) and exhibited a median particle size (D50) of ~500 nm. The water suspension was supplied by Höganäs AB, Höganäs, Sweden and exhibited a median particle size (D90) as approximately 3 µm. Prior to deposition, the suspension was homogenized using a Capco ball mill (Suffolk, U.K.) at 50 rpm for 1 h to ensure uniform dispersion of the YSZ particles and to minimize sedimentation arising from agglomerated particles settling at the base of the container.

### 2.2 Suspension plasma spraying

All spraying trials were carried out using the Mettech Axial III+ plasma spray system (Surrey, Canada), which is well known for its axial feedstock injection directly into the plasma plume and is classified as a three-cathode, high-power, high-enthalpy system. The suspension feedstock was delivered through a Mettech NanoFeed system at a feed rate of 100 mL/min. The NanoFeed unit operated under closed-loop conditions, enabling continuous recirculation of the suspension and facilitating rapid and straightforward switching between spray parameters (Fauchais & Montavon, 2010); (Mauer & Moreau, 2022).

### 2.3 In-flight particle measurement

In-flight particle temperature and velocity were measured using an Accuraspray 4.0 thermal spray diagnostic system (Tecnar Spray Sensors, Quebec, Canada) (Tecnar Spray Sensors, n.d.). This in-line sensor is capable of monitoring spray plume temperature (>1000 °C with 3% accuracy), particle velocity (5–1200 m/s with 2% accuracy), and plume stability, including intensity (2% accuracy) and positional fluctuation (±0.1 mm), over a 400 mm field of view. The reported in-flight temperature and velocity values represent averages of all particles traversing a large measurement volume of approximately 750 $mm^3$ (3 mm × 25 mm × 10 mm). Particle temperature was determined using a two-colour pyrometric technique, while velocity was calculated from the time taken for particles to pass between two optical slits in the sensor, producing differentiated signal pulses (Fauchais & Vardelle, 2010); (Mauer et al., 2011). A response time of 1 s was employed. The data presented correspond to mean values derived from 60 consecutive measurements acquired over a 60 s period once a stable spray plume had been established.

The ethanol and water based YSZ suspensions were sprayed using Axial III plasma torch with a current setting of 200 A and a stand off distance of 100 mm. $N_2$ was used as the atomising gas at a flow rate of 20 L/min, while the Ar, $N_2$, and $H_2$ plasma gas flows were varied between spray conditions. The water suspension feed rate was recorded as 100 mL/min. Mean in-flight particle temperature and velocity were measured using an AccuraSpray system. The same settings were executed for the new spray runs done for testing the model in the real world.

### 2.4 Dataset

The dataset comprises 74 SPS spray runs performed using YSZ suspensions in two solvents: ethanol and water. Each run is described by five input variables: argon (Ar), nitrogen ($N_2$), and hydrogen ($H_2$) gas flow rates in standard litres per minute (SLM), solvent boiling point (BP), and particle size (PS). BP encodes solvent identity as 78.37 °C for ethanol and 100 °C for water. In this dataset, PS co-varies with solvent regime, with mean particle sizes of approximately 0.45 µm for ethanol-based suspensions and 3.34 µm for water-based suspensions. Two target variables were modelled independently: mean in-flight particle temperature (°C) and mean particle velocity (m/s), which represent the thermal and kinetic particle states governing coating formation.

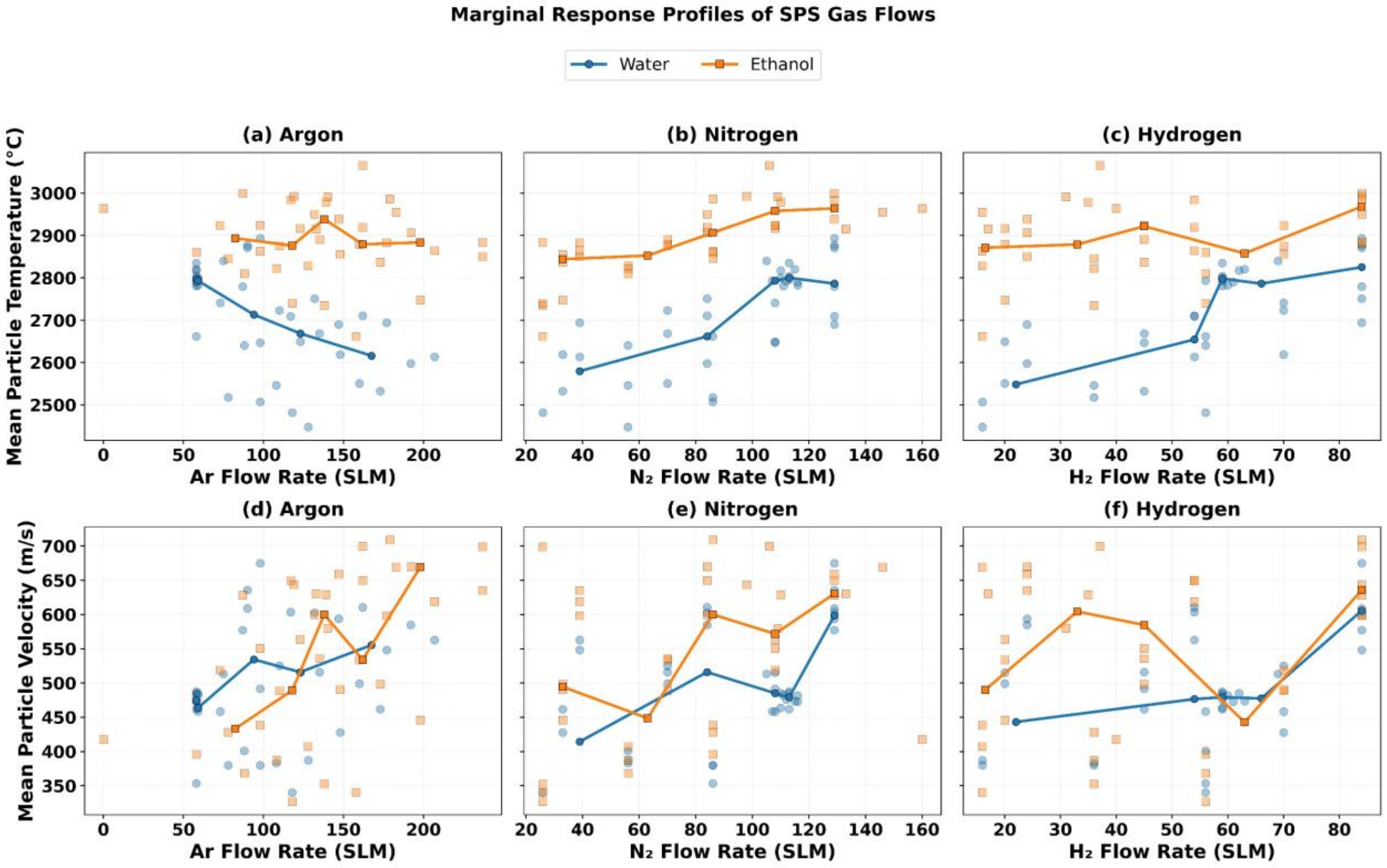

*Figure 1. Data profiles of particle temperature (a-c) and velocity (d-f) against Ar, $N_2$ and $H_2$ flow rates. Blue markers denote water and orange markers ethanol observations. Faded markers represent individual experiments. Solid lines connect the median gas flow and response values calculated from up to five approximately equal count bins for each solvent.*

Figure 1 shows the marginal relationships between Ar, $N_2$ and $H_2$ flow rates and the measured mean particle temperature and velocity for ethanol and water based YSZ suspensions. The faded markers represent individual SPS experiments, the solid lines connect the median response values calculated from five approximately equal count gas flow bins. The lines included in Figure 1 are for a descriptive summary of the data. The raw observations show experimental scatter, whereas the binned median profiles suggest that the particle responses vary in a gradual, non-uniform, and solvent dependent manner across the dataset.

## 2.5 Dataset Preprocessing and Experimental Design

All models were trained and evaluated under a consistent preprocessing pipeline to ensure comparability and prevent data leakage. The input variables, consisting of Ar, $N_2$, $H_2$, solvent boiling point, and particle size, were scaled to the range $[-1, 1]$ using Min–Max normalization (Pedregosa et al., 2011). This scaling was applied because gaussian-process kernels depend on distances between input points, and variables measured on different physical scales can otherwise dominate the covariance calculation. The target variable was also scaled to $[-1, 1]$ during training and transformed back to physical units before reporting prediction errors. Each target variable, which is particle temperature and velocity, had its own trained models, respectively.

The gaussian process optimisation settings were selected using validation performance during preliminary model development on the historical dataset. Model robustness was then assessed using stratified 5-fold cross-validation (Kohavi, 1995). Stratification was performed using solvent identity, where samples with boiling point close to 100 °C were treated as water-based suspensions and the remaining samples as ethanol-based suspensions. This ensured that both evaporation-dominated and higher-enthalpy solvent regimes were represented in each fold. For each fold, Min–Max scalers were fitted only on the training subset and then applied to the corresponding held-out test subset, ensuring that no test-set information entered the preprocessing stage.

Linear regression (Bishop, 2006), Random Forest (Breiman, 2001), XGBoost (Chen & Guestrin, 2016), feed-forward deep neural network (Bishop, 2006) and Gaussian process (GP) regression, implemented in the PyTorch-based GPyTorch library (Gardner et al., 2018), were chosen for training for this dataset. In each fold, the model was trained on four folds and evaluated on the remaining held-out fold. Predictive performance was quantified using root mean squared error (RMSE), mean absolute error (MAE), and coefficient of determination ($R^2$). The gaussian-process model returns a full predictive distribution; uncertainty behaviour was also assessed using 95% predictive interval coverage and mean predictive interval width.

New real world SPS experimental spray runs were used as unseen validation experiments. These experiments were not included during model cross validation and were used to assess whether the gaussian-process predictions and predictive intervals remained reliable under unseen operating conditions. This validation step was included to test not only predictive accuracy, but also the practical calibration of the model uncertainty under real world SPS experiments.

## 2.6 Gaussian Process Regression Model

The descriptive profiles of Figure 1 motivated the evaluation of flexible nonlinear regression model for SPS particle state prediction. Amongst other nonlinear models, Gaussian process (GP) regression model stood out because of its ability to combine nonlinear regression with a probabilistic representation of uncertainty, which is useful when experimental data is limited and additional experimental runs are expensive.

A GP treats the unknown relationship between the SPS inputs and the particle response as distribution over plausible response functions:

$$f(x) \sim GP\big(m(x),\ k(x, x')\big) \tag{1}$$

In Equation 1, $m(x)$ is the mean function and $k(x, x')$ is the covariance function. The covariance function expresses the principle that similar SPS operating conditions are more likely to produce similar particle responses, rather than imposing one mathematical function for particle temperature and velocity. The experimental observations then update this prior structure to learn the response surface supported by the data.

Separate exact GP regression models were trained for mean particle temperature and velocity. Each model used a constant mean function and a scaled 2.5 Matérn covariance function with automatic relevance determination (ARD) (Rasmussen & Williams, 2005) . The Matérn 2.5 kernel represents continuous nonlinear response surfaces while allowing local changes in gradient. It's smooth enough to reflect the continuity of gas particle interactions but does not impose the excessively smooth behaviour assumed by a squared exponential kernel. ARD assigned a separate learned length scale to Ar, $N_2$, $H_2$, solvent boiling point, and particle size, because boiling point and particle size co-varied with the suspension regime, their learned length scales were not interpreted as independent measures of the influence of solvent properties and particle size. A short length scale indicates that the model detects more rapid response variations over the measured range of that input.

$$y_i = f(x_i) + \varepsilon_i \, , \, \varepsilon_i \sim N(0, \sigma_n^2) \tag{2}$$

In Equation 2, $x_i$ is the input vector, $f(x_i)$ is the true underlying function that connects the inputs to the outputs, $\varepsilon_i$ represents the experimental noise, $N(0, \sigma_n^2)$ the noise follows as gaussian distribution with a mean of zero and variance of $\sigma_n^2$. A gaussian likelihood was used to estimate this variation from the training data.

The theoretical GP components were implemented in GPyTorch using the constant mean function, scaled Matérn 2.5 ARD covariance function, and gaussian likelihood. For each training fold, the kernel length scales, output scale and likelihood noise parameter were learned by maximising the exact marginal log likelihood using AdamW. A learning rate of 0.1, zero weight decay, the temperature model used an initial likelihood noise value of 0.01 in scaled target space, and 33 optimisation iterations were used whereas the velocity model used 500 iterations and an initial likelihood noise value of 0.05. The respective target configuration was held constant across both targets and all cross-validation evaluations.

For an unseen SPS condition $x_o$, the trained GP produced a likelihood level predictive distribution:

$$p\left(y_{pred} \middle| \, x_o, \, D\right) = N\left(\mu_{pred}, \sigma_{pred}^2\right) \tag{3}$$

Equation 3 shows the $\mu_{pred}$ is the predicted mean response and $\sigma_{pred}$ includes the uncertainty in the learned response together with the experimental variation represented by the gaussian likelihood. This is the theoretical feature that distinguishes the GP from the point prediction models used in this study. It returns both a prediction and principled uncertainty estimate from the same fitted model.

Nominal 95% predictive intervals were calculated as:

$$\mu_{pred} \pm 1.96\sigma_{pred} \tag{4}$$

These intervals represent the plausible range for a future run level mean particle temperature and velocity measurement.

Exact GP inference requires operations on an $N \times N$ covariance matrix and becomes computationally expensive for very large datasets. However, with 74 SPS experiments, exact inference was practical and retained the full predictive distribution without approximation.

## 2.7 Uncertainty guided experimental selection

The trained gaussian process model was used to support the selection of new SPS spray runs conditions for real world testing. For any candidate condition $x$ , the model provides a predictive mean $\mu(x)$ and the predictive standard deviation $\sigma(x)$ , allowing each candidate to be assessed in terms of both expected response and prediction uncertainty.

Candidate spray conditions were restricted to the experimentally feasible SPS operating domain to ensure that all selected conditions were physically meaningful and suitable for stable spraying. The candidates were then assessed using an uncertainty-guided acquisition criterion (Jones et al., 1998) based on Expected Improvement (EI):

$$EI(x) = \left[\mu(x) - f_{tgt}\right]\Phi(Z) + \sigma(x)\phi(Z) \tag{5}$$

$$Z = \frac{\mu(x) - f_{tgt}}{\sigma(x)} \tag{6}$$

In equations 5 and 6, $\mu(x)$ is the GP predictive mean, $\sigma(x)$ is the predictive standard deviation, $f_{tgt}$ is the target response given by the user, $\Phi(Z)$ is the cumulative distribution function of the standard normal distribution and $\phi(Z)$ is the probability density function of the standard normal distribution.

The target based expected improvement acquisition criterion was used to prioritise feasible SPS conditions relative to a user defined response specified target for either particle temperature or velocity. It balances exploitation of conditions predicted to exceed the specified target with exploration of conditions where the GP identifies the greater predictive uncertainty (Greenhill et al., 2020). High scoring candidates were ranked within each solvent regime and then experimentally sprayed to assess model performance under previously unseen SPS conditions. To assess the location of the new conditions relative to the training data, a three-dimensional convex hull was constructed from the Ar, $N_2$ and $H_2$ flow rates separately for each solvent regime. Conditions outside their respective solvent specific hull were classified as extrapolative in gas flow space. Exact 95% confidence intervals were also calculated using the exact binomial method for the solvent specific temperature and velocity interval coverage.

## 2.8 Sensitivity Analysis and response curves

Following the model selection, the final gaussian-process model was refitted using the full SPS dataset for post hoc interpretation. Sensitivity analysis was performed separately for observations representing the ethanol and water suspensions regimes. Local sensitivities were calculated from the partial derivatives of the GP predictive mean with respect to Ar, $N_2$ and $H_2$ flow (Solak et al., 2002). The derivatives were evaluated using automatic differentiation in PyTorch (Paszke et al., 2019) and transformed from scaled units to physical units, giving sensitivities in °C per SLM for particle temperature and m/s per SLM for particle velocity. For each gas and solvent regime, median absolute derivative across the evaluated observations was used to summarise the typical magnitude of the GP predicted local sensitivity. The median was selected to reduce the influence of extreme local gradients. This dataset conditioned statistic differs from the mean squared derivative based measure discussed by (Sobol’ & Kucherenko, 2009). The median derivative sign was used to summarise the predominant modelled response direction.

One-dimensional response curves were generated to visualise the nonlinear relationships learned by the GP. For each solvent regime, a single gas-flow input was varied across its feasible experimental range, with the solvent descriptors fixed to the relevant regime and the remaining variables set to representative operating contexts. The sensitivity results are interpreted as model-based associations within the available dataset and not as proof of independent physical causation.

# 3. Results

The results are organised to evaluate the GP model framework in terms of predictive accuracy, external validation, and physical interpretability. The analysis first assesses the predictive performance of the Matérn ARD GP model for mean particle temperature and mean particle velocity using out-of-fold test predictions. This is followed by a brief comparison against alternative regression models to assess the selection of the gaussian Process framework for the main analysis. The uncertainty behaviour of the model is then examined through predictive interval width and validation coverage. Finally, the experimentally selected validation points and gradient-based sensitivity analysis are used to assess whether the model provides physically meaningful interpretation of SPS gas–particle behaviour.

### 3.1. Predictive performance of the GP model

The predictive performance of the final GP model was evaluated using out-of-fold test predictions. This evaluation provides a robust estimate of model generalisation where each prediction is made for a data point that was not included during training of the corresponding fold model. The predicted values were compared against the measured in-flight particle temperature and velocity using RMSE, MAE, and $R^2$.

*Table 1. Average predictive performance scores of the regression models across five folds for mean in-flight particle temperature.*

| Model | Train RMSE (°C) | Test RMSE (°C) | Train MAE (°C) | Test MAE (°C) | Train ($R^2$ %) | Test ($R^2$ %) |
| --- | --- | --- | --- | --- | --- | --- |
| **GP** | **28** | **42** | **22** | **33** | **96** | **91** |
| **Linear Regression** | 45 | 40 | 36 | 34 | 87 | 94 |
| **XGBoost** | 21 | 51 | 14 | 40 | 97 | 82 |
| **Random Forest** | 37 | 49 | 29 | 35 | 93 | 82 |
| **DNN** | 28 | 47 | 21 | 34 | 96 | 84 |

**Root mean squared error (RMSE)**

**Mean absolute error (MAE)**

**Coefficient of determination ($R^2$)**

For the mean particle temperature in Table 1, the GP model achieved a pooled out-of-fold predictions across the five cross validation folds with the RMSE of 42.388 °C, MAE of 32.965 °C, and $R^2$ of 91%. The predicted values followed the ideal prediction line across the full temperature range, showing that the model captured the main nonlinear relationship between plasma gas composition, solvent descriptors, and particle heating. The corresponding training diagnostic yielded an RMSE of 28.395 °C, MAE of 21.728 °C, and $R^2$ of 96%. The increase in error from training to out-of-fold testing indicates the expected reduction in performance under held-out evaluation, but the model still retained strong generalisation.

*Table 2. Average predictive performance scores of the regression models across five folds for mean in-flight particle velocity.*

| Model | Train RMSE (m/s) | Test RMSE (m/s) | Train MAE (m/s) | Test MAE (m/s) | Train ($R^2$ %) | Test ($R^2$ %) |
|---|---|---|---|---|---|---|
| **GP** | **17** | **24** | **13** | **18** | **97** | **94** |
| **Linear Regression** | 25 | 23 | 20 | 22 | 93 | 94 |
| **XGBoost** | 14 | 54 | 11 | 36 | 98 | 64 |
| **Random Forest** | 23 | 51 | 18 | 31 | 94 | 68 |
| **DNN** | 18 | 21 | 13 | 16 | 97 | 95 |

**Root Mean Squared error (RMSE)**

**Mean Absolute Error (MAE)**

**Coefficient of determination ($R^2$)**

For mean particle velocity in Table 2, the GP model achieved a pooled out-of-fold predictions across the five cross validation folds with the RMSE of 24.197 m/s, MAE of 18.185 m/s, and $R^2$ of 94%. The predicted and measured velocities showed close agreement, with most points clustering near the ideal prediction line. The training diagnostic gave an RMSE of 16.531 m/s, MAE of 12.572 m/s, and $R^2$ of 97%. Similar to the temperature model, the velocity model showed a moderate training-to-test performance reduction but maintained high predictive accuracy under held-out evaluation. Actual vs predicted plots for the GPyTorch model shown in Figure 2 and Figure 3 for the temperature and velocity model respectively.

Linear, ensemble, and neural-network regression models were trained to identify the most suitable modelling framework for SPS particle-state prediction. Linear regression achieved a lower reported RMSE for particle temperature, while the gaussian process achieved a slightly lower temperature MAE. For particle velocity, the neural network achieved the lowest reported RMSE. The gaussian process nevertheless provided competitive point predictions with predictive intervals, allowing its uncertainty to be assessed through cross validation and the new SPS experiments.

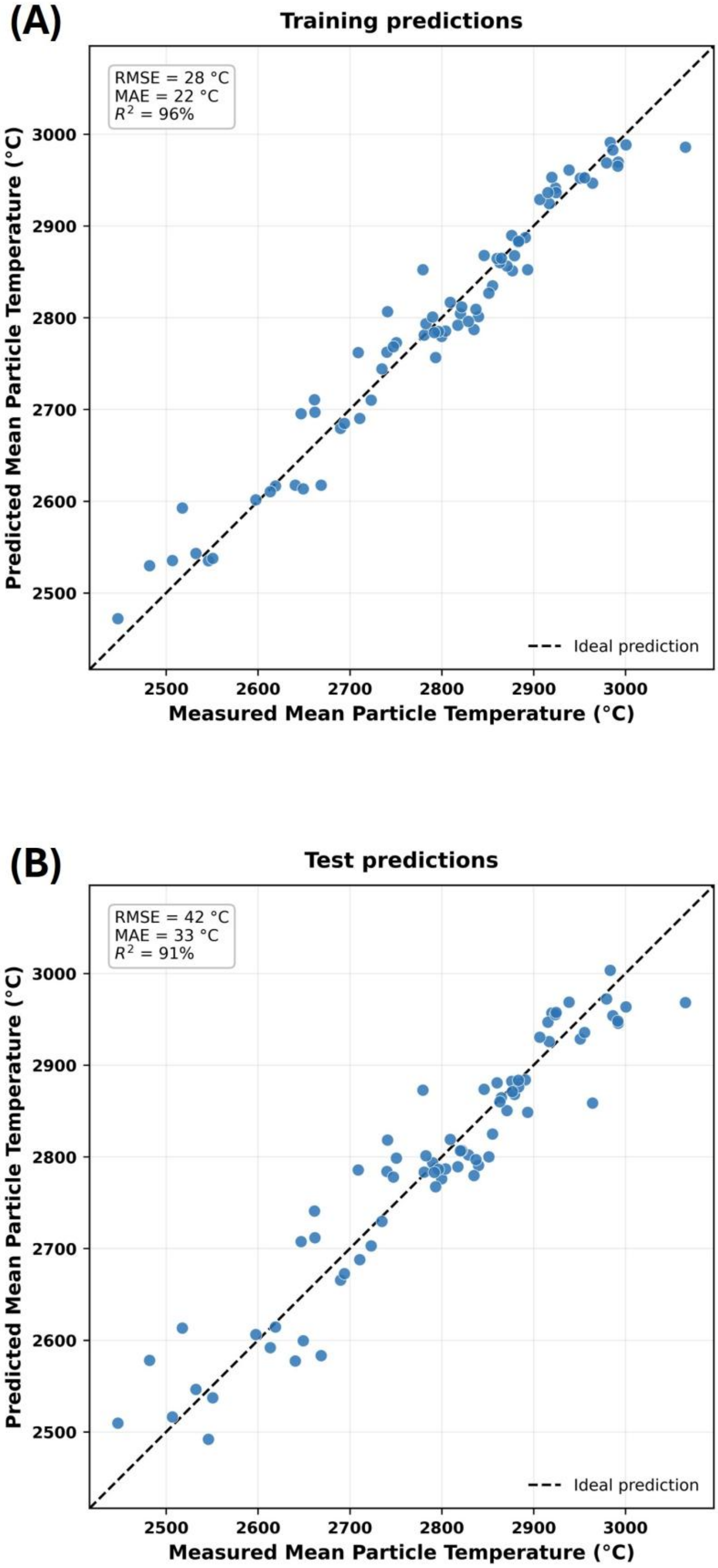

*Figure 2. Actual vs Predicted plots for the GP temperature model in (A) Train and (B) Test datasets.*

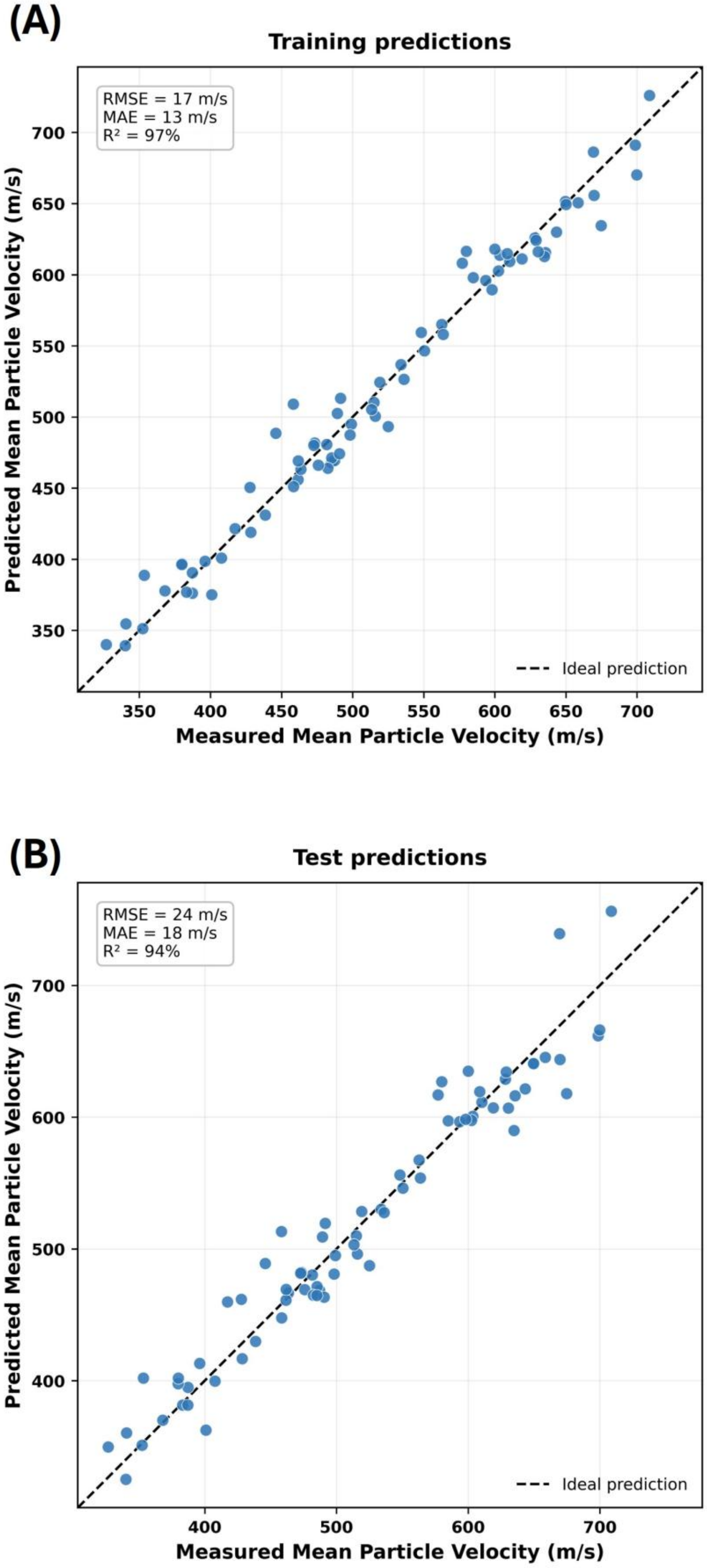

*Figure 3. Actual vs Predicted plots for the GP velocity model in (A) Train and (B) Test datasets.*

### 3.2. Prospective SPS candidate selection

The eight prospective SPS conditions were selected in a single acquisition round using expected improvement for particle temperature, with a reference threshold of $f_{tgt}$ = 2800 °C. The target-based acquisition procedure identified prospective SPS conditions across the water and ethanol-based suspension solvents. Table 3 and Table 4 list the gas flow composition selected for the subsequent experimental assessment. Figure 4 and Figure 5 show the locations of these conditions relative to the previously available ethanol and water datasets, respectively. The selected conditions included both the solvents supported by the existing data and less densely represented regions, allowing the subsequent experiments to assess the transferability of the GP predictions and associated predictive intervals.

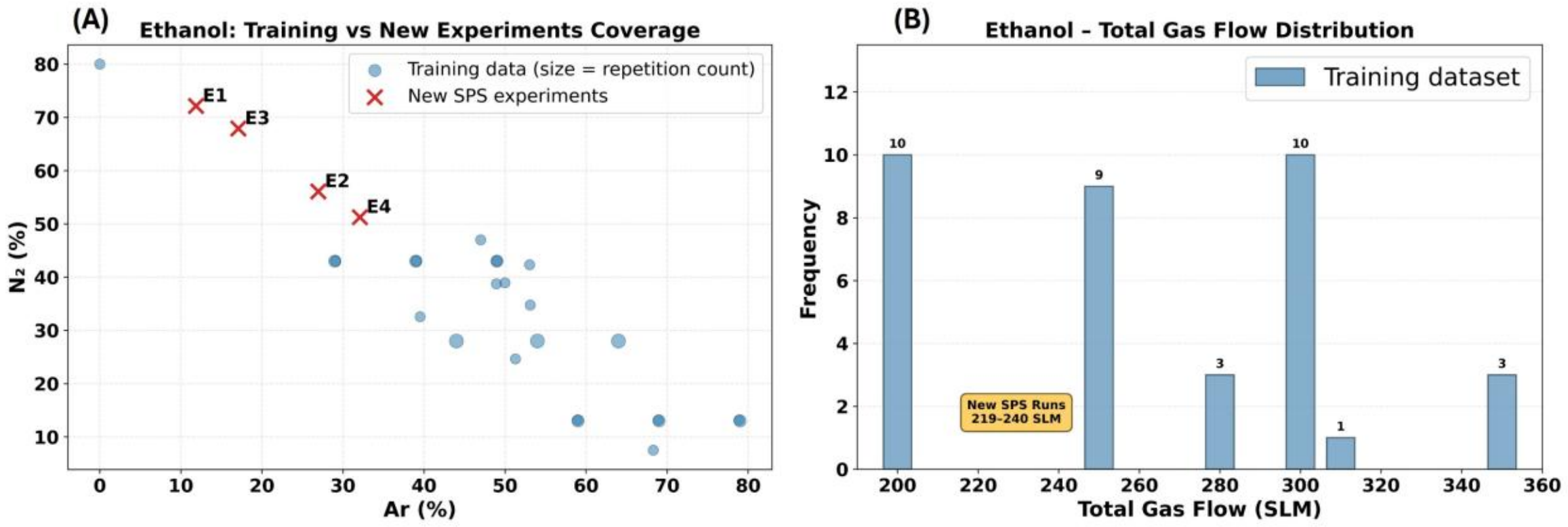

*Figure 4. Candidate compositions chosen for ethanol suspension. (A) New gas compositions (B) New gas flow rates sprayed to validate the model.*

*Table 3. Gas compositions selected for ethanol suspension from single round of EI algorithm*

| Spray Run | Total Gas Flow (SLM) | Argon (SLM) | Nitrogen (SLM) | Hydrogen (SLM) |
| --- | --- | --- | --- | --- |
| **1** | 219 | 26 | 158 | 35 |
| **2** | 230 | 62 | 129 | 39 |
| **3** | 240 | 41 | 163 | 36 |
| **4** | 240 | 77 | 123 | 40 |

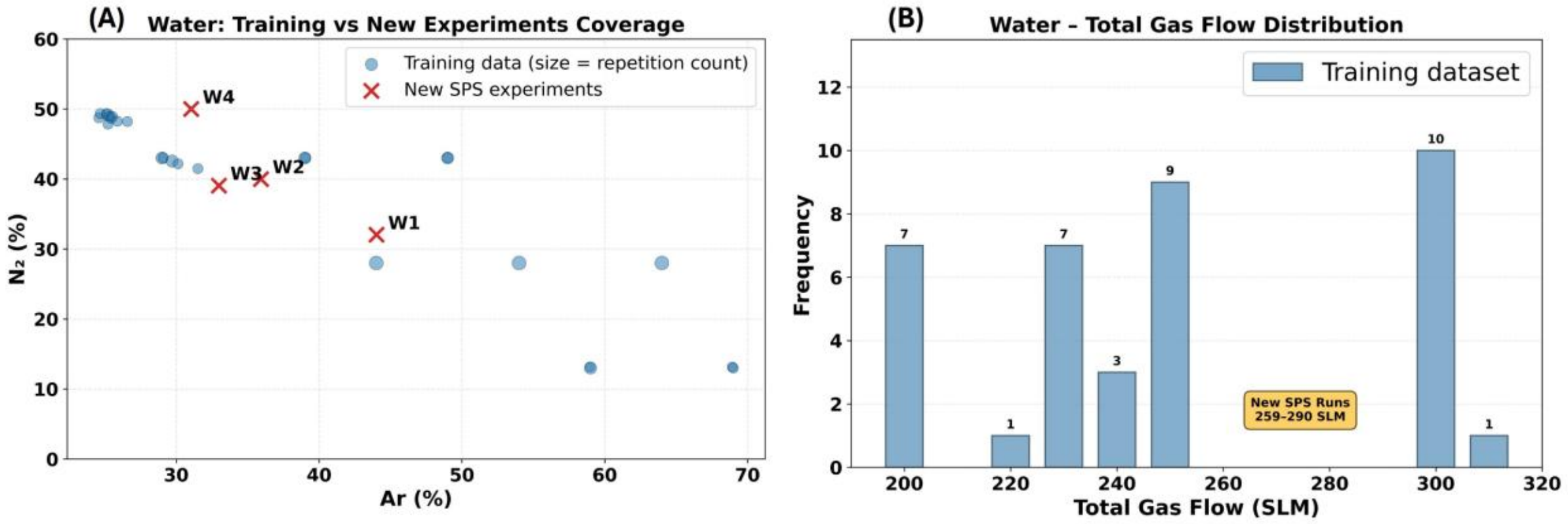

*Figure 5. Candidate compositions chosen for Water Suspension. (A) New gas compositions (B) New gas flow rates sprayed to validate the model.*

*Table 4. Gas compositions for Water suspension from single round of EI algorithm*

| Spray Run | Total Gas Flow (SLM) | Argon (SLM) | Nitrogen (SLM) | Hydrogen (SLM) |
| --- | --- | --- | --- | --- |
| **1** | 259 | 114 | 83 | 62 |
| **2** | 270 | 97 | 108 | 65 |
| **3** | 279 | 92 | 109 | 78 |
| **4** | 290 | 90 | 145 | 55 |

Figure 4 and Figure 5 show the distribution of the existing SPS ethanol and water dataset, and the location of the newly selected experimental validation runs shown in red. The new ethanol and water spray conditions were selected using an Expected Improvement-based acquisition score calculated from the GP-predicted particle response and associated uncertainty for candidate gas compositions that were not already represented in the training dataset.

As shown in Table 3 and Table 4 selected compositions were chosen to fill gaps in the ethanol and water process space, across the individual Ar, $N_2$ and $H_2$ gas-flow combinations. The validation set included both interpolation cases, where the new compositions were located within or close to the existing data distribution, and extrapolation cases, where the compositions tested less-represented regions of the process space. This allowed the model to be evaluated not only on its predictive accuracy but also on its ability to generalise to previously unseen SPS gas compositions.

### 3.3. Uncertainty calibration and Validation using new real world SPS experiments

The uncertainty performance of the GPyTorch model was evaluated using held-out cross-validation (CV) predictions and new real world SPS experimental spray runs. The temperature model produced a mean 95% predictive interval width of 166.88 °C, while the velocity model produced a mean width of 94.79 m/s in the CV run. Across the held-out folds, the nominal 95% predictive intervals covered 68 of 74 temperature observations (91.9%) and 69 of 74 velocity observations (93.2%). Across the evaluated interval levels, observed coverage generally followed the nominal coverage, although coverage at the 95% level was slightly lower than expected. The mean negative log predictive density was 5.178 for temperature and 4.568 for velocity. Across the held out cross validation predictions, the mean predictive variance was separated into learned likelihood noise and uncertainty in the GP response. For particle temperature, these components accounted for 63.5% and 36.5% of the pooled mean predictive variance, respectively; for particle velocity, the corresponding contributions were 62.7% and 37.3%. The mean learned noise variances were 1182.84 $°C^2$ for temperature and 393.04 $(m/s)^2$ for velocity, corresponding to standard deviations of approximately 34.4 °C and 19.8 m/s, respectively. Thus, learned noise was the larger component for both responses, while GP response uncertainty also made a substantial contribution.

*Table 5. Temperature model predictions vs experimental spray runs for water suspension*

| Run | Predicted temperature (°C) | Experimental temperature (°C) | Lower 95% PI (°C) | Upper 95% PI (°C) | Within 95% PI? |
| --- | --- | --- | --- | --- | --- |
| **1** | 2716.2 | 2731 | 2639.8 | 2792.6 | Yes |
| **2** | 2784.2 | 2756 | 2709.7 | 2858.7 | Yes |
| **3** | 2822.2 | 2781 | 2746.7 | 2897.8 | Yes |
| **4** | 2797.3 | 2793 | 2707.5 | 2887.1 | Yes |

*Table 6. Temperature model predictions vs experimental spray runs for ethanol suspension*

| Run | Predicted temperature (°C) | Experimental temperature (°C) | Lower 95% PI (°C) | Upper 95% PI (°C) | Within 95% PI? |
| --- | --- | --- | --- | --- | --- |
| **1** | 2945.3 | 2887 | 2853.9 | 3036.6 | Yes |
| **2** | 2940.4 | 2857 | 2857.8 | 3023.1 | No |
| **3** | 2954.5 | 3088 | 2861.0 | 3048.0 | No |
| **4** | 2944.1 | 2939 | 2864.2 | 3024.0 | Yes |

*Table 7. Velocity model predictions vs experimental spray runs for water suspension*

| Run | Predicted velocity (m/s) | Experimental velocity (m/s) | Lower 95% PI (m/s) | Upper 95% PI (m/s) | Within 95% PI? |
|---|---|---|---|---|---|
| **1** | 524.1 | 522 | 482.4 | 565.8 | Yes |
| **2** | 553.2 | 542 | 512.3 | 594.1 | Yes |
| **3** | 568.4 | 560 | 527.1 | 609.7 | Yes |
| **4** | 588.7 | 599 | 539.4 | 637.9 | Yes |

*Table 8. Velocity model predictions vs experimental spray runs for ethanol suspension*

| Run | Predicted velocity (m/s) | Experimental velocity (m/s) | Lower 95% PI (m/s) | Upper 95% PI (m/s) | Within 95% PI? |
|---|---|---|---|---|---|
| **1** | 465.5 | 434 | 412.5 | 518.5 | Yes |
| **2** | 501.7 | 459 | 455.1 | 548.3 | Yes |
| **3** | 504.9 | 543 | 447.4 | 562.4 | Yes |
| **4** | 525.3 | 517 | 480.9 | 569.7 | Yes |

The eight new SPS experiments in Table 5, Table 6, Table 7 and Table 8 showed nearly identical 95% predictive interval width, for temperature it was 165.9 °C, indicating that the magnitude of the temperature uncertainty remained consistent with its mean width when the model was applied to new spray conditions. All four water-based temperature measurements fell within their corresponding predictive intervals, while for ethanol, two measurements were not covered, “New spray run 2” was approximately 0.8 °C below the lower boundary, and “New spray run 3” was approximately 40 °C above the upper boundary.

The eight new SPS experiments produced a 95% predictive interval width of 93.64 m/s, similar to the cross-validation mean of 94.79 m/s. All four water-based and all four ethanol-based experimental velocity measurements fell within their corresponding predictive intervals, resulting in an external velocity coverage of 100%. Figure 6 and Figure 7 presents the corresponding run level of temperature and velocity results, allowing direct visualisation of the predicted and experimental measurements with their associated 95% predictive intervals.

For the four ethanol experiments, predicted temperatures range from 2940.4 °C to 2954.5 °C, whereas the measurements ranged from 2857 °C to 3088 °C. The highest measured temperature was 23 °C above the reported training data maximum of 3065 °C. The solvent specific convex hull analysis identified ethanol runs 1 and 3 and water run 4 as outside their respective training gas flow hulls. Their unscaled Euclidian distances to the nearest same solvent training conditions were 26.55 SLM, 41.3 SLM and 31.4 SLM, respectively. Although ethanol run 2 was inside its solvent specific hull, it had a relatively large nearest training distance of 39.03 SLM, the second largest among the four-ethanol validation runs. The observed temperature predictive interval coverage was 100% for water (4/4 experiments) and 50% for ethanol (2/4 experiments). The corresponding exact 95% confidence intervals for these coverage estimates were 39.8%-100% and 6.8%-93.2%, respectively. For particle velocity, all four-water based and all four ethanol-based measurements fell within their respective 95% predictive intervals, giving an overall coverage of 8/8 (100%) for the new experiments. The exact 95% confidence interval for the estimated coverage probability was 39.8%-100% for each solvent regime.

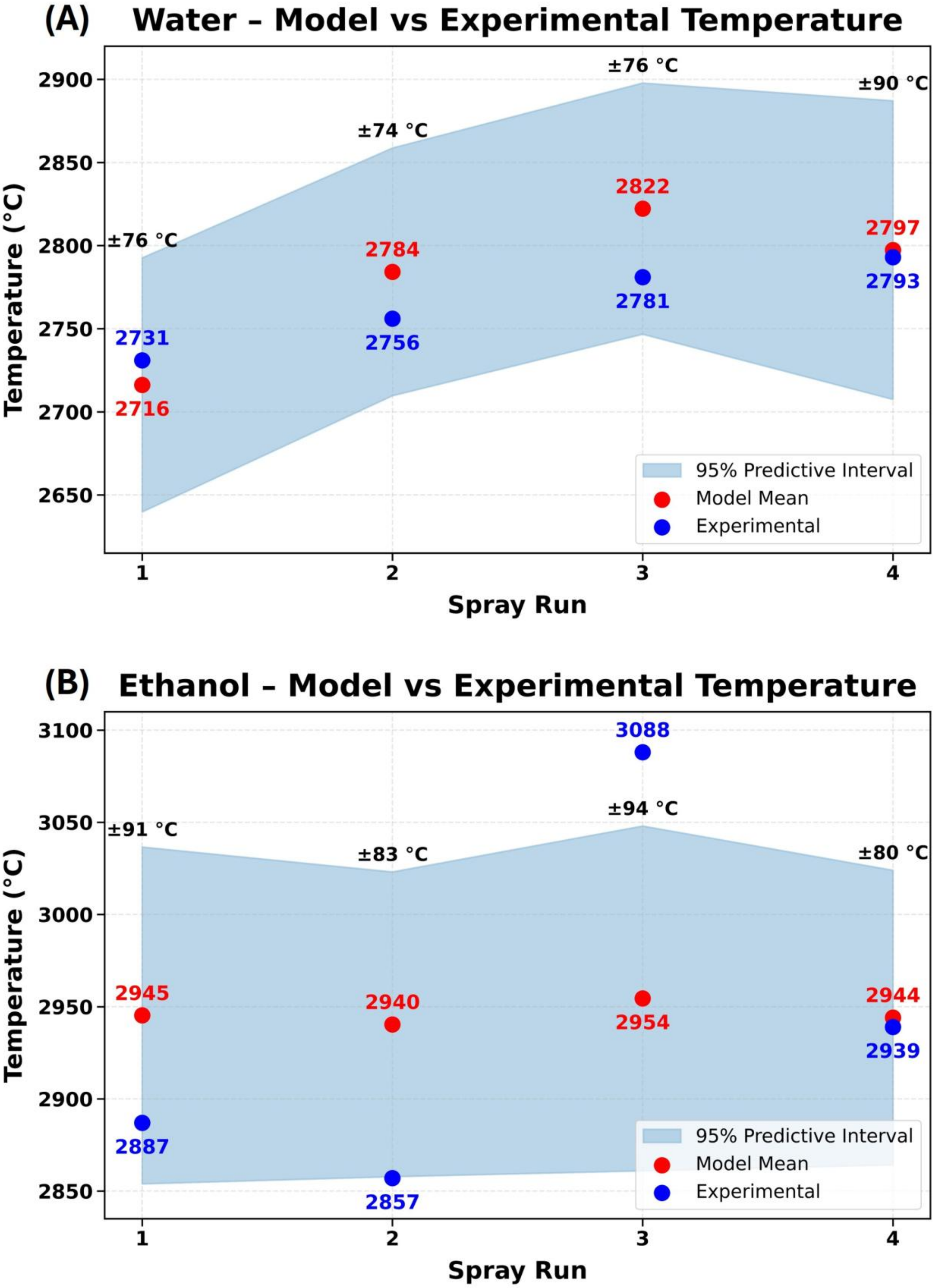

*Figure 6. Performance of the GP temperature model on new SPS experimental runs. ± values denote the 95% predictive interval half widths.*

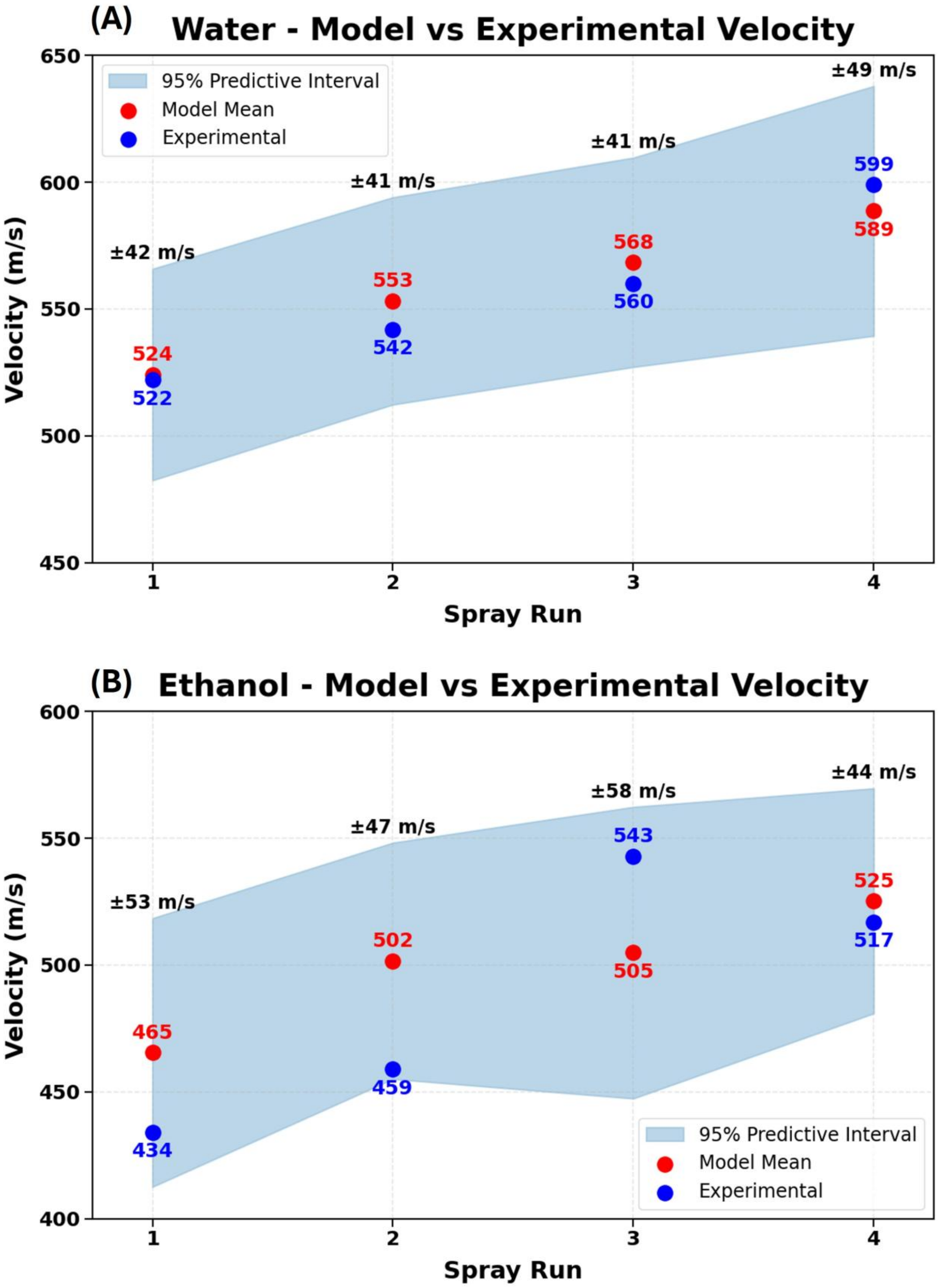

*Figure 7. Performance of the GP velocity model on new SPS experimental runs. ± values denote the 95% predictive interval half widths.*

### 3.4. Global Sensitivities

Global sensitivities were quantified using the median absolute partial derivatives of the gaussian-process mean function in GPyTorch with respect to each input variable. These derivatives, expressed in physical units (°C per SLM or m/s per SLM), represent the typical change in particle temperature or velocity produced by a one-unit change in each gas flow. Directionality was determined from the median gradient sign, indicating whether increasing Ar, $N_2$ or $H_2$ SLM/flowrate generally increased or decreased the predicted response. Sensitivities were evaluated separately for ethanol and water regimes.

For particle temperature, ethanol-based suspensions showed $N_2$ as the dominant contributor, with a median sensitivity of approximately 2.26 °C per SLM, followed by hydrogen at 1.57 °C per SLM and argon at 0.69 °C per SLM. All three gases exhibited positive gradients. In the water regime, $H_2$ became the dominant contributor (3.59 °C per SLM), exceeding $N_2$ (2 °C per SLM), while Ar exhibited a weaker magnitude (0.34 °C per SLM) and a negative median gradient.

For particle velocity, sensitivity was more balanced. In ethanol, $N_2$ again showed the largest effect (3.188 m/s per SLM), followed by Ar (2.38 m/s per SLM) and $H_2$ (1.87 m/s per SLM). In water, $N_2$ (2.55 m/s per SLM), Ar (2.15 m/s per SLM), and $H_2$ (1.95 m/s per SLM) contributed evenly.

These gradient-based sensitivities quantify the relative influence of each gas on in-flight particle behaviour and provide a solvent-conditioned map of gas–property coupling in SPS.

### 3.5 One-Dimensional Gas response trends

The individual gas effects were visualized using one-dimensional response plots which generated Ar (SLM), $N_2$ (SLM), and $H_2$ (SLM) for both suspensions' ethanol and water. In these plots, one gas was varied continuously across its experimental range while all other inputs were fixed at representative low (10th percentile), median (50th percentile), or high (90th percentile) conditions observed in the dataset as shown in

Table 9. Each curve as shown in Figure 8 represents the predicted particle temperature and velocity, respectively as a function of a single gas variable under different background contexts. The blue, orange, and green curves correspond to the low, median, and high-context settings, respectively. Figure 8 shows each unconstrained response curve, the selected gas flow was varied across its solvent specific experimental range. The remaining gas flows were held at their respective percentile anchors.

*Table 9. The Percentile Anchors (10th / 50th / 90th Percentiles)*

| **Regime** | **Ar (SLM)** | **$N_2$ (SLM)** | **$H_2$ (SLM)** |
|---|---|---|---|
| **Ethanol** | 82.5 / 136.5 / 195 | 29.5 / 84 / 129 | 16.5 / 42.5 / 84 |
| **Water** | 58 / 94 / 165.3 | 39 / 107.5 / 129 | 22.8 / 59 / 84 |

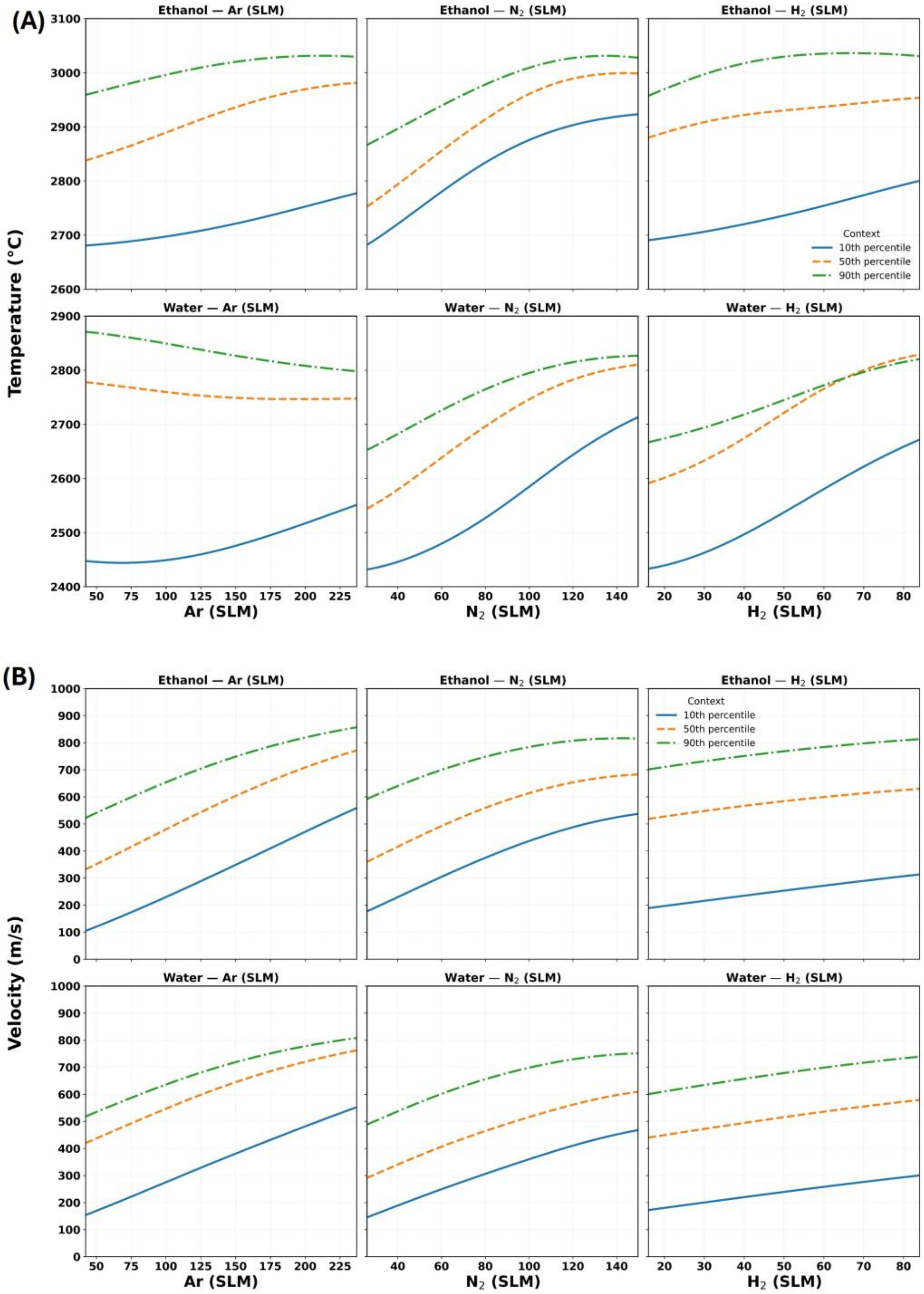

*Figure 8. Predicted one-dimensional gas response curves for particle temperature (A) and velocity (B) in ethanol and water solvents. Temperature and velocity responses are*

*shown as functions of Ar, $N_2$, and $H_2$ flow while holding other gases at the percentile anchors respectively.*

Across both regimes, the predicted responses displayed physically consistent, smoothly varying behavior, capturing the expected directional dependencies of each gas. Subtle nonlinearities were evident, particularly in the higher flow regions of $H_2$ and $N_2$, where the gradients steepened under high-energy contexts. In the ethanol suspension, the low, median, and high contextual curves remained closely grouped, reflecting a narrower but well-defined operational range; while the water suspension showed wider contextual separation, most notably for $H_2$ and $N_2$ indicating that the model successfully resolved stronger sensitivity and broader variability under elevated enthalpy conditions.

## 4. Discussion

The results show that the gaussian process model provided competitive predictive accuracy and predictive intervals whose coverage and width were assessed using cross validation and new SPS experiments. This GP model demonstrates not only the accuracy of the models but also the practical value for experimental planning. The following discussion will interpret the models in terms of model performance, the role of uncertainty quantification, and experimental validation.

### 4.1 Gaussian Model Performance

The GP model showed strong generalization for both SPS responses. The temperature model achieved an out-of-fold RMSE of 42 °C, MAE of 33 °C, and $R^2$ of 91%, while the velocity model achieved an RMSE of 24 m/s, MAE of 18 m/s, and $R^2$ of 94%. These results indicate that the models captured more than 90% of the observed variation in particle temperature and velocity.

The GP's competitive performance is plausibly related to the match between its Bayesian formulation and the characteristics of the SPS dataset. First, the prior defined how the model expected the SPS response to behave before learning from the experiments. The Matérn-2.5 kernel assumed that the SPS responses would vary continuously with the inputs while allowing relatively sharp local changes, peaks, and nonlinear transitions rather than enforcing an excessively smooth response surface. ARD allowed the model to learn that some inputs were more influential than others. Second, the likelihood accounted for measurement noise and normal experimental variation, so the model was not forced to reproduce every small fluctuation in the data. The posterior then combined these initial assumptions with the experimental observations to learn the most likely relationship between the inputs and particle responses. Finally, the predictive distribution used this learned relationship to provide both a predicted value and an uncertainty range for each unseen spray condition (Rasmussen & Williams, 2005) .

The slightly stronger velocity performance suggests that particle acceleration was more consistently represented by the selected inputs. Temperature showed more variation due to solvent evaporation, particle heating and melting, residence time, and plasma fluctuations.

## 4.2. Predictive Uncertainty and results from the using the real world SPS spray runs

The reliability of the predictive distributions was first assessed during cross-validation. The mean 95% predictive interval width was 166.88 °C for temperature and 94.79 m/s for velocity. These values represent the typical uncertainty produced when the models predicted spray conditions on test data sets during the cross-validation process. The learned noise term accounted for 63.5% and 62.7% of the mean predictive variance which is corresponding to the standard deviations of 34.4 °C and 19.8 m/s for temperature and velocity, respectively. This indicates that a substantial proportion of the uncertainty reported by the fitted models was associated with variation represented by the noise term. This variation may include measurement fluctuations and process factors not captured by the model inputs.

The models were then evaluated using eight newly conducted SPS spray runs containing both interpolation and extrapolation conditions. Three runs were classified as extrapolative: “Water suspension spray run 4” and “Ethanol suspension spray runs 1 and 3”. The remaining runs were located close to the previously represented experimental region. The new experiments showed that the mean predictive interval width was 165.9 °C for temperature and 93.64 m/s for velocity, both similar to their respective cross-validation mean widths.

The temperature predictions show all four water solvent measurements fell within their corresponding predictive intervals. The “Ethanol suspension spray runs 1 and 4” were covered, “Ethanol suspension spray run 2” which had a large training distance even though it was inside its solvent specific hull was only approximately 0.8 °C below the low interval boundary and “Ethanol suspension spray run 3” was approximately 40 °C above the upper interval boundary. This resulted in a temperature coverage of 75% across the eight experiments. The accurate prediction of the extrapolative “Water suspension spray run 4” suggests that the model retained the main water-based thermal trend beyond the densely sampled region; however, the reduced coverage for the extrapolative ethanol conditions indicates that the model did not fully represent the highest-temperature behaviour in this regime.

The velocity predictions show all eight experimental measurements fell within their 95% predictive intervals, including “Water suspension spray run 4” and “Ethanol spray runs 1–3”. This indicates that the learned relationship between the process of inputs and particle acceleration transferred more consistently to unseen conditions than the corresponding temperature relationship. The predictive intervals provided a useful indication of model reliability while also identifying the ethanol temperature regime as the main area requiring additional experimental data (Memon et al., 2024).

The findings from the predictive intervals show that the velocity intervals captured the measured responses for all the conditions tested, whereas the two ethanol temperature measurements identified conditions where the temperature intervals did not fully encompass the observed response. The results therefore provide an initial assessment of the framework under selected new conditions while highlighting where further experimental data would be valuable.

## 4.3. Global Sensitivity and one-dimensional response trends

The global sensitivity analysis showed that the influence of plasma gases depended strongly on the suspension solvent and the predicted particle response. Ethanol suspension, $N_2$ showed the greatest overall influence on particle temperature and velocity (Mauer & Vaßen, 2025). Water suspension, $H_2$ became more influential for particle temperature (Dolmaire et al., 2021). Ar had a comparatively smaller effect on temperature but remained relevant to particle velocity through its contribution to the total gas flow and momentum of the plasma jet (Tillmann et al., 2021).

The solvent dependent sensitivity rankings are supported by the physical interactions between the injected suspension and the plasma jet. When the relatively cold suspension enters the high temperature plasma, part of the available thermal energy is initially used to heat the droplets and evaporate the solvent before the released particles can be heated effectively. Ethanol has a lower boiling temperature and requires less energy for vaporisation than water. The total energy required to heat and vaporize ethanol is ~0.8 MJ/kg, compared with ~2.6 MJ/kg for water, therefore ethanol produces a smaller local cooling effect within the plasma jet (Fazilleau et al., 2006); (Pateyron et al., 2013). Under these conditions, the rapid heat transfer capability provided by $H_2$ is less critical, while the contribution of $N_2$ to the thermal energy and enthalpy of the plasma through molecular excitation, dissociation and recombination becomes relatively more prominent. $N_2$ containing plasmas can exhibit higher volumetric enthalpy at high temperatures (Mauer & Vaßen, 2025), providing a physically plausible explanation for the greater $N_2$ sensitivity in the ethanol suspension.

Water requires considerably more energy for heating and evaporation and consequently causes stronger local cooling of the plasma jet (Fazilleau et al., 2006) ; (Waldbillig & Kesler, 2011). A greater and more rapid transfer of energy is therefore required to evaporate the solvent and subsequently heat the released particles. Mauer & Vaßen (2025) showed that $H_2$ has higher thermal conductivity than $N_2$ over almost the entire calculated temperature range from 0 K to 20,000 K at 100 kPa. The high thermal conductivity of $H_2$ together with the energy transfer associated with its dissociation and recombination, enhances heat transfer from the plasma to the suspension droplets and particles. Although $H_2$ has a higher thermal conductivity than $N_2$ in an isolated gas comparison, particle heating in SPS is governed by the transport behaviour of the complete $Ar$-$N_2$-$H_2$ plasma mixture (Mauer & Vaßen, 2025). The addition of $H_2$ can modify both heat transfer and the kinetic history of the particles. Dolmaire et al. (2021) reported that in SPS increasing the $H_2$ fraction from approximately 3% to 12% of the total gas flow increased the plasma hot zone length by 13% and resulted in a longer particle time of flight within that hot zone. A reduction in particle velocity can also increase the time available for heating a particle in a fixed spray distance; however, the direction and magnitude of this effect depend on the gas mixture and operating constraints (Mauer & Vaßen, 2025). The greater $H_2$ sensitivity identified by the GP for water is therefore interpreted as a plausible coupled response to the larger evaporative-cooling demand, involving both heat-transfer and thermal-exposure effects (Ganvir et al., 2019).

The one-dimensional response curves further supported the global sensitivity rankings. Variables with larger median absolute gradients generally produced steeper changes in the predicted particle responses, whereas variables with lower sensitivity produced flatter response trends. The curves also showed that the effect of each gas varied across the operating range. Differences between the $10^{th}$, $50^{th}$ and $90^{th}$ percentile context curves demonstrated that the response to an individual gas depended on the surrounding gas composition (Gaudin et al., 2026) .

The water-based response curves showed greater separation between the different operating contexts, particularly for $H_2$ and $N_2$, reflecting the stronger dependence of water-based particle heating on the combined process conditions. The ethanol curves were generally more closely grouped, consistent with the easier evaporation of ethanol and its lower thermal demand. The agreement between the gradient-based sensitivity rankings, the one-dimensional response curves and the established solvent–plasma interactions are consistent with the GP having captured physically plausible, solvent-dependent relationships governing particle heating and acceleration in SPS.

## 5. Conclusion

This study developed and experimentally assessed an uncertainty aware machine learning framework for SPS using 74 ethanol and water-based experiments. Its contribution lies in combining gaussian process prediction of particle temperature and velocity with model guided selection of new spray conditions, predictive interval assessment and solvent conditioned sensitivity analysis. Together, these elements connect particle state prediction with experimental decision making and interpretation of the learned process behaviour.

The gaussian process models achieved cross validated $R^2$ values of 91% for temperature and 94% for velocity, with RMSE values of 42.4 °C and 24.2 m/s and MAE values of 33 °C and 18.2 m/s, respectively. The measured temperature ranged from 2447.5 °C to 3065 °C, while velocity ranged 326 m/s to 708 m/s. Relative to these observed ranges, the RMSE values represented approximately 6.9% and 6.3%, respectively. The models therefore provided predictive information across the particle state ranges represented in the dataset.

The nominal 95% predictive intervals contained 68 of 74 temperature observations (91.9%) and 69 of 74 velocity observations (93.2%) during cross validation. Their mean widths were 166.88 °C and 94.79 m/s, corresponding to average half widths of approximately ± 83.4 °C and 47.4 m/s, respectively. The mean negative log predictive density was 5.18 for temperature and 4.57 for velocity. The learned noise term accounted for 63.5% and 62.7% of mean predictive variance, respectively. This breakdown provides an indication of the contribution of the modelled noise term, rather than a direct measurement of sensor noise.

Eight model suggested spray experiment, excluded from model development, were used to assess the framework under new real-world conditions. The 95% predictive intervals contained all eight velocity measurements and six of the eight temperature measurements. All four water-based temperature measurements were covered, whereas two of the four ethanol-based measurements fell outside their intervals. One ethanol measurement was 0.8 °C below its lower bound, while another was 40 °C above its upper bound. The latter measurement, 3088 °C, also exceeded the training data maximum by 23 °C.

The assessment of gas flow coverage added context to these results. Three of the eight new conditions lay outside their respective solvent specific training data convex hulls. Two of the ethanol measurements outside their predictive intervals, one was associated with a condition inside the ethanol hull and the other with a condition outside it. This illustrates why both predictive uncertainty and the relationship of a candidate condition to the available data are useful when assessing new SPS experiments.

The sensitivity analysis provided further insight into the modelled gas particle relationships. For temperature, $N_2$ showed the greatest median absolute sensitivity in the ethanol suspension, at 2.26 °C/SLM, compared with 1.58 °C/SLM for $H_2$. The water suspension showed $H_2$ as the greatest sensitivity at 3.59 °C/SLM, compared with 2.05 °C/SLM for $N_2$. For particle velocity, the sensitivities of the three gases were of the same order of magnitude and were more closely grouped in the water suspension. $N_2$ nevertheless showed the highest median sensitivity in both ethanol and water, at 3.19 m/s per SLM and 2.55 m/s per SLM, respectively. The temperature trends reflect the contribution of $N_2$ to plasma enthalpy and the importance of hydrogen assisted heat transfer under the greater thermal demand of water.

The framework provides a way to assess candidate SPS conditions using both predicted particle states and their associated uncertainty. The results also show where further experiments are needed, particularly for ethanol temperature predictions. This framework could also be adapted to other thermal spray processes using suitable process specific data.

## Acknowledgements

This work was supported by the Engineering and Physical Sciences Research Council (EPSRC) (grant number EP/V010093/1).

## CRediT authorship contribution statement

DKCR: Conceptualization, Methodology, Software, Formal analysis, Data curation, Visualization, Writing – original writing, review & editing. VH: Methodology, Investigation, Data curation. KL: Collection of initial dataset. NC: Formal analysis, Validation, Investigation, Software. Geert De Maere: Supervision, Resources, Project administration. Grazziela Figueredo: Conceptualization, Resources, Writing – review & editing, Supervision, Funding acquisition, Project administration. Tanvir Hussain: Conceptualization, Resources, Writing – review & editing, Supervision, Funding acquisition, Project administration.

## Declaration of competing interest

The authors declare that they have no known competing financial interests or personal relationships that could have appeared to influence the work reported in this paper.

## Data Availability

Data will be made available from the corresponding author upon reasonable request to the corresponding author.

## Declaration of generative AI and AI-assisted technologies in the manuscript preparation process

During the preparation of this work, the authors used ChatGPT (OpenAI) to assist with language editing and organisation of manuscript text. The authors reviewed and edited all output as needed and take full responsibility for the content of the published article.